%% file: main.tex
\documentclass[acmsmall,screen,nonacm]{acmart}
\usepackage{placeins}
\usepackage{wrapfig}
\newcommand{\tongmingaffiliation}{\affiliation{%
  \institution{Beijing Tongming Lake Information Technology Application Innovation Center}
  \city{Beijing}\country{China}}}

\begin{document}

\author{Zihao Zhang}
\orcid{0009-0004-1620-6887}
\affiliation{
    \institution{Nanjing University}
    \city{Nanjing}
    \country{China}}
\tongmingaffiliation
\email{zihaozhang@smail.nju.edu.cn}

\author{Yi Fang}
\orcid{0009-0007-6975-9719}
\affiliation{
  \institution{Peking University}
  \city{Beijing}
  \country{China}
}
\email{chnfy@stu.pku.edu.cn}

\author{Siyuan He}
\orcid{0009-0002-7130-5592}
\affiliation{%
  \institution{Purdue University}
  \city{West Lafayette}
  \country{USA}
}
\email{he662@purdue.edu}

\author{Songlin Jia}
\orcid{0009-0008-2526-0438}
\affiliation{%
  \institution{Purdue University}
  \city{West Lafayette}
  \country{USA}
}
\email{jia137@purdue.edu}

\author{Qianchuan Ye}
\orcid{0000-0002-5977-5236}
\affiliation{
  \institution{University at Buffalo}
  \city{Buffalo}
  \state{NY}
  \country{USA}
}
\email{qcye@buffalo.edu}

\author{Yuan Yao}
\orcid{0000-0002-6913-6542}
\affiliation{\institution{Nanjing University}\city{Nanjing}\country{China}}
\tongmingaffiliation
\email{y.yao@nju.edu.cn}

\author{Zhe Zhou}
\orcid{0000-0003-3900-7501}
\correspondingauthor
\affiliation{
  \institution{Peking University}
  \city{Beijing} 
  \country{China} 
}
\tongmingaffiliation
\email{zhouzhe956@pku.edu.cn}

\author{Tao Xie}
\orcid{0000-0002-6731-216X}
\affiliation{\institution{Peking University}\city{Beijing}\country{China}}
\tongmingaffiliation
\email{taoxie@pku.edu.cn}

\title{PL-Bench: Can LLM Agents Construct Mechanized Proofs of Type System Metatheory?}
\input{abstract}
\maketitle

\input{introduction}
\input{benchmark}
\input{evaluation}
\FloatBarrier
\input{discussion}
\input{conclusion}

\begin{acks}
We thank Chengpeng Wang, Assistant Professor of Computer Science at the National University of Singapore, for his help with the experiments.
We also thank Minghai Lu (Purdue University) and Litao Zhou (The University of Hong Kong) for helpful discussions on the design and evaluation of PL-Bench.
\end{acks}

\bibliographystyle{ACM-Reference-Format}
\bibliography{references}
\end{document}

%% file: abstract.tex
\begin{abstract}
Large language model (LLM) agents can assist mathematical research, but their ability to prove theorems about programming language type systems is less well understood.
Mathematics competitions and well-known open problems provide common benchmarks for evaluating agents. Type-system research lacks a similarly established collection of proof problems.
We introduce PL-Bench, a benchmark of 100 tasks covering 145 theorems drawn from the Rocq artifacts of type-system papers published over the past decade.
Each task supplies the authors' definitions and theorem statements and requires mechanized proofs.
The tasks range from type safety to the correctness of algorithms used in proof-assistant kernels.
With five hours per task, four of five agents solved at least 90 tasks, and GPT-6.2 Astra solved 99.
Each of these four agents used fewer lines of proof code than the original authors on over 80\% of its solved tasks.
GPT-6.2 Sol solved more tasks in Rocq and Lean~4 than in Isabelle/HOL. Across five variable-binding encodings in Rocq, Sol generally found proofs fastest with the locally nameless representation or de Bruijn indices.
These results show that once researchers specify a type system and its intended properties, they can delegate most of the formal proof work to leading LLM agents.
We release the benchmark tasks and evaluation code at \href{https://github.com/zzhisthebest/PL-Benchmark}{\textcolor{blue}{\texttt{https://github.com/zzhisthebest/PL-Benchmark}}}.
\end{abstract}

%% file: introduction.tex
\section{Introduction}

AI systems are helping mathematicians tackle some of the hardest open problems in their field. Alpöge, for example, reported using Claude to develop a proof of the Riemann Hypothesis, accompanied by a formalization in Lean~\cite{alpoge2026riemann,sutherland2026riemann}. OpenAI has also released Lean formalizations of hundreds of mathematical results~\cite{openai2026math}. The correctness of these formalized results is checked using proof assistants: once a mathematical argument is formalized, a proof assistant can check whether it establishes the stated theorem without relying on the judgment of the model that proposed it.

Research on programming languages (PL), particularly on type systems, provides the theoretical foundations for proof assistants, which underpin these advances in AI-assisted mathematics. Lean, for instance, builds on dependent type theory and implements algorithms for checking proofs~\cite{demoura2021lean4}.
The theory behind proof checking is foundational to the use of Lean and Rocq in AI-assisted mathematics: whether a kernel accepts a proof depends on how it checks types and definitional equality. The designers of McTT, a verified proof-assistant kernel, proved that its type-checking algorithm agrees with the declarative typing rules~\cite{jang2025mctt}. Could AI, in turn, assist PL researchers with projects such as McTT?

However, existing benchmarks give little attention to type-system research in PL. They use proof assistants to evaluate automated provers on problems ranging from olympiad mathematics~\cite{zheng2022minif2f} and machine learning theory~\cite{liu2026mlpbench} to software verification~\cite{ye2026verina,ye2026vero}.
Mathematics competitions and widely recognized open problems give researchers common targets. The lack of comparable benchmarks for type-system metatheory makes it difficult to assess how well AI agents can assist PL research across a broad range of type systems.

Type-system research often requires proofs that connect a set of typing rules to the behavior of programs or to an algorithm that checks them. For example, a type-safety theorem shows that well-typed programs do not get stuck, while soundness and completeness establish that a type-checking algorithm accepts exactly the programs admitted by the rules.
For a dependent type system used as a logic, \emph{logical consistency} ensures that no closed term inhabits the empty type. Without this guarantee, a proof assistant could accept a proof of falsehood.
The study of such properties is called the \emph{metatheory} of a type system.
In programming language research, a formal proof checked by a proof assistant is commonly called a \emph{mechanized proof}.
The POPLmark Challenge gave researchers a common set of metatheory problems on which to compare proof assistants and techniques for formalizing such arguments~\cite{aydemir2005poplmark}. In the era of LLM agents, we therefore ask: \emph{How well do these agents perform at proving theorems from published research on type systems?}

To answer this question, we propose PL-Bench, a benchmark of 100 proof tasks with 145 target theorems drawn from the Rocq artifacts of published papers on type systems. Each task provides the definitions, rules, and theorem statements from the original development and asks the agent to supply the missing proofs. %
PL-Bench covers type-system research broadly and includes theorems about the design of proof assistants themselves. For example, three tasks come from McTT~\cite{jang2025mctt}: Tasks~27 and~28 establish the completeness and soundness of normalization by evaluation, respectively, and Task~94 establishes that the bidirectional type-checking algorithm agrees with the declarative typing rules.
We aim to support the use of agents in type-system research, particularly in the development and verification of proof assistants.

Evaluating five LLM agents on PL-Bench yields three findings.
First, \textbf{leading LLM agents can now prove most theorems that arise in type-system research.} With five hours per task, four agents solved at least 90 of the 100 Rocq tasks. GPT-6.2 Astra solved 99, compared with 56 for DeepSeek Flash.
Second, how a theorem is formalized matters. GPT-6.2 Sol solved 97 tasks in Rocq and 96 in Lean~4, compared with 88 in Isabelle/HOL. Within one hour, Sol solved 15 of 20 tasks with each of the locally nameless and de Bruijn encodings, compared with seven to ten for the other three encodings. After five hours, it solved 19 or 20 tasks with every encoding.
Third, the four highest-scoring agents generally produced shorter proofs than the original authors: each used fewer lines of code on more than 80\% of the tasks it solved. DeepSeek Flash showed the opposite pattern, with a median increase of 48\% in proof length.

Our contributions are summarized as follows:
\begin{itemize}
\item We introduce PL-Bench, a benchmark of 100 proof tasks covering 145 theorems about type-system metatheory drawn from research published over the past decade.
\item To our knowledge, PL-Bench is the first benchmark for LLM agents to explicitly target correctness theorems about proof-assistant kernels, including the algorithms they use to check types and decide definitional equality.
\item We evaluate five LLM agents on PL-Bench and compare their proofs with those of the original authors. Through controlled comparisons across three proof assistants and five variable-binding encodings, we show how formalization choices affect which theorems an agent proves and how quickly it proves them.
\end{itemize}

The rest of the paper is organized as follows. Section~\ref{sec:benchmark} describes the construction of PL-Bench. Section~\ref{sec:evaluation} evaluates the performance of LLM agents, examines their sensitivity to formalization choices, and compares their proofs with those of the original authors. Section~\ref{sec:discussion} discusses the implications of our findings, threats to validity, and directions for future work. Section~\ref{sec:conclusion} concludes the paper.

%% file: benchmark.tex
\section{PL-Bench}
\label{sec:benchmark}

\newcommand{\TopicFigure}{%
\begin{wrapfigure}{r}{.45\linewidth}
  \vspace{-\intextsep}
  \centering
  \includegraphics[width=\linewidth]{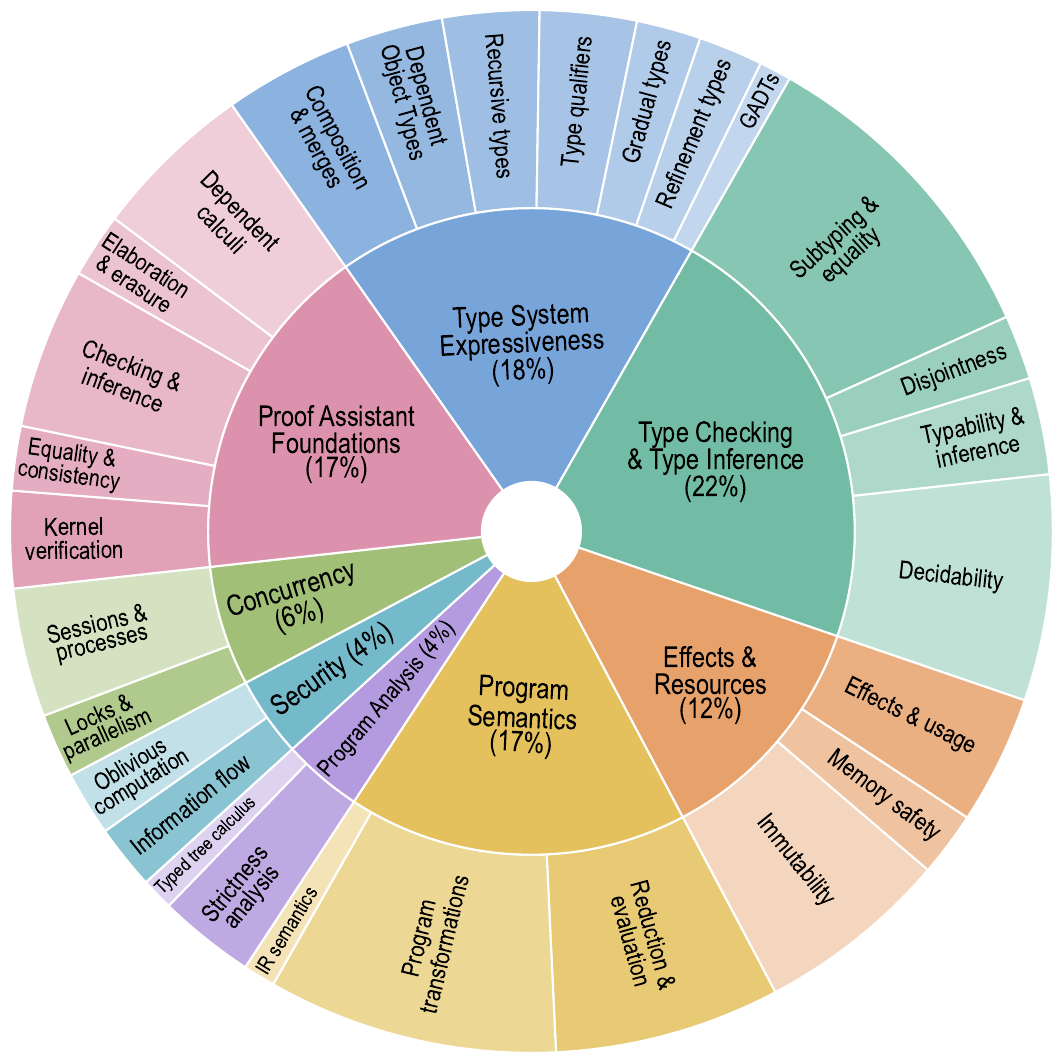}
  \captionsetup{singlelinecheck=false}
  \caption[Topic distribution of PL-Bench]{Topic distribution of PL-Bench. The inner ring shows the share of the 100 tasks in each of eight research areas. The outer ring divides these areas into 28 subtopics.%
    }
  \Description{The 100 tasks cover type checking and type inference (22), type system expressiveness (18), proof assistant foundations (17), program semantics (17), effects and resources (12), concurrency (6), program analysis (4), and security (4). Three of the 17 tasks on proof assistant foundations concern kernel verification.}
  \label{fig:topic-distribution}
\end{wrapfigure}}
\TopicFigure
\paragraph{Task sources and selection.}
PL-Bench comprises 100 proof tasks covering 145 target theorems drawn from papers on programming language type systems published over the past decade.
The papers appeared at LICS, OOPSLA, POPL, ECOOP, ICFP, PEPM, CPP, ESOP, FORTE, FSCD, PPDP, and TYPES and in the journals \emph{ACM TOPLAS} and \emph{Fundamenta Informaticae}.
In selecting tasks, we look for results stated in the main text of the source paper and take the corresponding theorem statements from the authors' publicly available Rocq formalization.
A single paper can contribute several tasks. For example, \emph{Recursive Subtyping for All}~\cite{zhou2023recursive} contributes two: one asks for a proof that reduction preserves typing, and the other asks for a proof that subtyping is decidable.
Conversely, we may group several theorems into one task when they jointly establish a single result, as with the soundness and completeness of an algorithm.
We include only source code whose license permits modification and redistribution. For example, the proof code for Task~043 carries the MIT License~\cite{liu2025dcoi}, and the authors of the artifact for Tasks~084 and~085 released their proofs under CC~BY~4.0~\cite{jiang2025higherrank}.

\paragraph{Task specification.}
Each task is a standalone Rocq project. We fixed the checker version at Rocq~9.1.0~\cite{rocq910} so that all agents faced the same proof-checking environment across artifacts originally developed with different releases.
Where necessary, we updated the original code to work with this version. We retain the language definitions, inference rules, and external libraries from the original artifact needed to state the target theorems. We remove the proofs and any auxiliary definitions and lemmas used only in those proofs. A solution must prove all target theorems without changing the supplied definitions or theorem statements. It may introduce new auxiliary definitions and lemmas.
We use Rocq's \texttt{Print Assumptions} to identify the axioms on which the original proofs of the target theorems depend. These axioms form the set of permitted axioms for the task.

\paragraph{Topic coverage.}
Figure~\ref{fig:topic-distribution} shows the topic distribution of PL-Bench.
Our taxonomy draws on the calls for papers for ICFP, CPP, and ITP~\cite{icfp2026topics,cpp2026topics,itp2026topics} and POPL session titles~\cite{popl2026program}. We assigned each task to one subtopic based on the main question its target theorems address, consulting the source papers' subject classifications and author keywords where available.
Type checking and type inference form the largest area, with 22 tasks. Of the 17 tasks we group under proof assistant foundations, three directly address verification of the McTT kernel. The other 14 concern related type theories and algorithms, including logical consistency, type inference, and elaboration.

\paragraph[Task variants.]{Task variants.}
We translated all 100 Rocq tasks into Lean~4.30.0 and Isabelle2025/HOL~\cite{demoura2021lean4,isabelle2025}, giving us three versions of each task. We also selected 20 tasks with nontrivial variable binding that admit all five representations in Table~\ref{tab:binding-example}. For each of these tasks we prepared five Rocq versions, varying the representation of binders while keeping the intended theorem fixed. We count each underlying task once, regardless of how many versions it has.

%% file: evaluation.tex
\section{Evaluation}
\label{sec:evaluation}

We evaluate PL-Bench through three research questions:
\begin{enumerate}
  \item[\textbf{RQ1.}] How well do current LLM agents perform on PL-Bench?
  \item[\textbf{RQ2.}] How do the choice of proof assistant and the representation of variable binding affect which tasks an agent solves and how quickly it solves them?
  \item[\textbf{RQ3.}] How do the proofs produced by LLM agents compare with the original authors' proofs of the same theorems?
\end{enumerate}

\subsection{Experimental Setup}

We evaluate five LLM agents on the 100 Rocq tasks in PL-Bench. We use Codex for GPT-6.2 Astra and GPT-6.2 Sol~\cite{openai2026astra,openaicodexcli}, and Claude Code for Claude Opus 5.5 and Claude Sonnet 5.5~\cite{anthropic2026opus,anthropic2026sonnet,anthropicclaudecode}. Following Terminal-Bench 4.1~\cite{terminalbench41}, we also use Claude Code for the open-source model DeepSeek Flash (October 17 release)~\cite{deepseek2026flash}. We set reasoning effort to \texttt{high} throughout. We hold the agent fixed at GPT-6.2 Sol with Codex in two further experiments using the task variants described in Section~\ref{sec:benchmark}.
We evaluate each agent once per task, allowing up to five hours to complete the proof. Our pilot experiments indicated that five hours was a generous time budget for these tasks.
To prevent agents from retrieving reference proofs outside the task materials, we run each task in an isolated project sandbox with external network access disabled. A single turn is one invocation of the agent and may include multiple edits and calls to the proof assistant. If a turn ends without a verified solution, the runner resumes the same session using the remaining time. A task is solved only if the proof assistant accepts proofs of all target theorems and none of those proofs depends on an axiom outside the task's permitted set. We report both the number of tasks solved in the first turn (\emph{One turn}) and the total number solved within the time budget (\emph{Solved}).

\subsection{RQ1: Agent Performance on PL-Bench}

\begin{table}[!htbp]
\caption{Percentage of the 100 PL-Bench Rocq tasks solved on the first turn and within five hours. All configurations use high reasoning effort.}
\label{tab:rq1-agent-performance}
\centering
\begin{tabular}{@{}lrr@{}}
\toprule
Agent (model + harness) & First turn & Within 5 hours \\
\midrule
GPT-6.2 Astra + Codex         & \textbf{93\%} & \textbf{99\%} \\
GPT-6.2 Sol + Codex           & 88\% & 97\% \\
Claude Opus 5.5 + Claude Code & 88\% & 97\% \\
Claude Sonnet 5.5 + Claude Code & 77\% & 90\% \\
DeepSeek Flash + Claude Code  & 37\% & 56\% \\
\bottomrule
\end{tabular}
\end{table}

With a five-hour budget per task, success rates ranged from 56\% to 99\% across the five configurations (Table~\ref{tab:rq1-agent-performance}). Given the formal definitions and target statements, GPT-6.2 Astra with Codex proved 99 of the 100 research-level tasks, including 93 on the first turn. Not all agents approached this level of performance: DeepSeek Flash with Claude Code solved 56 tasks under the same budget.

The first-turn success rate measures the fraction of tasks solved in a single agent invocation, whereas the five-hour success rate also counts tasks solved by resuming the same session within the remaining budget. Across configurations, 6 to 19 tasks were solved after the first turn. DeepSeek Flash had the largest gain: it solved 37 tasks on the first turn and another 19 on subsequent turns, for a total of 56.

\begin{figure}[htbp]
\centering
\includegraphics[width=\linewidth]{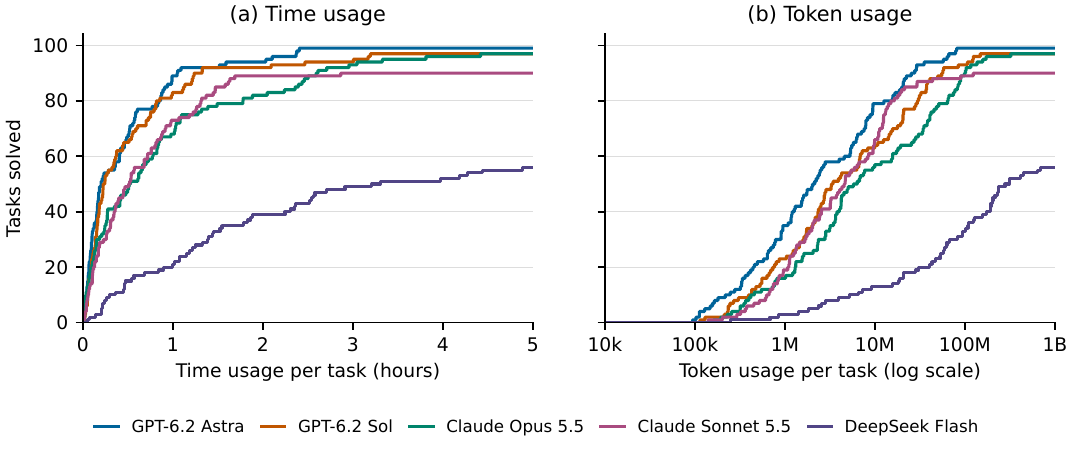}
\caption{Agent performance on PL-Bench (Rocq). The curves show how the cumulative number of tasks solved grows with (a) time spent or (b) tokens used per task. Token counts include input and output tokens.}
\Description{Step curves for five agents. In both panels Astra finishes at 99 tasks, Sol and Opus at 97, Sonnet at 90, and DeepSeek Flash at 56.}
\label{fig:rq1-curves}
\end{figure}

We also examined model performance in terms of time and token usage. Figure~\ref{fig:rq1-curves}(a) and (b) show that models with higher final success rates generally solve more tasks under the same time or token budget. Before performance saturates, the cumulative number of tasks solved grows approximately logarithmically with the time or token budget.

\subsection[RQ2: Sensitivity to Formalization Choices]{RQ2: Sensitivity to Formalization Choices}

\subsubsection[Proof assistants]{Proof assistants}
We evaluated GPT-6.2 Sol with Codex on all three versions under the same per-task time budget.

\begin{figure}[!htbp]
\centering
\includegraphics[width=\linewidth]{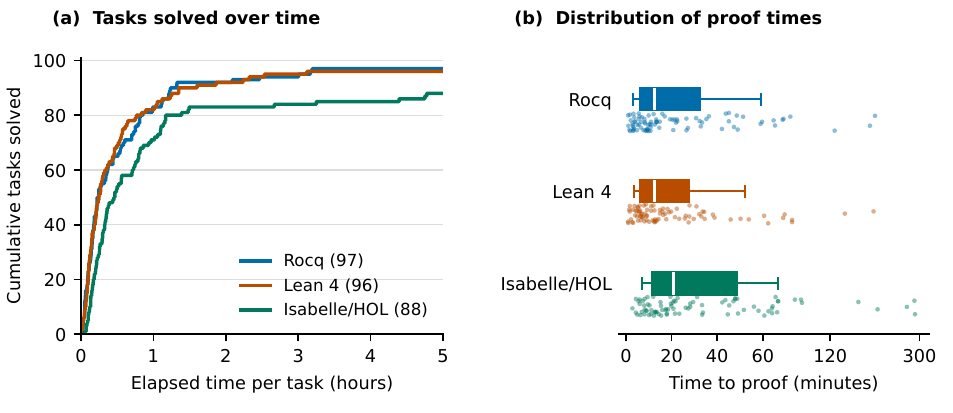}
\caption{Results for GPT-6.2 Sol with Codex across three proof assistants. (a) Cumulative number of tasks solved over time. (b) Each box plot summarizes the time to the first accepted proof (in minutes, including earlier turns) for the same 86 tasks solved in all three assistants. The box spans the 25th to 75th percentiles, the white line marks the median, and the whiskers extend to the 10th and 90th percentiles. The time scale is linear up to 60 minutes and logarithmic thereafter.}
\Description{Left: the five-hour totals are 97 for Rocq, 96 for Lean 4, and 88 for Isabelle/HOL. Right: on the 86 tasks solved across all assistants, median times are 12.4, 12.5, and 21.0 minutes respectively.}
\label{fig:rq2-proof-assistants}
\end{figure}

The choice of proof assistant affected both which theorems the agent could prove within the budget and how long it took to prove the same theorem. With five hours per task, the agent solved 97\% of the tasks in Rocq, 96\% in Lean 4, and 88\% in Isabelle/HOL (Figure~\ref{fig:rq2-proof-assistants}(a)). These rates alone do not tell us whether the agent struggled in Isabelle/HOL only on a few hard theorems or needed more time on most theorems. To distinguish these possibilities, we compared the time to the first accepted proof for each of the 86 tasks solved in all three assistants (Figure~\ref{fig:rq2-proof-assistants}(b)). Rocq was faster than Lean 4 on 41 tasks and Lean 4 was faster on the other 45. By contrast, on 76 of the 86 tasks, the agent took longer in Isabelle/HOL than in either Rocq or Lean 4. The median per-task time ratio was 1.72 for Isabelle/HOL relative to Rocq and 1.69 for Isabelle/HOL relative to Lean 4. Thus, the gap extends beyond the tasks the agent failed to solve: even among the theorems it proved in all three assistants, most took longer in Isabelle/HOL.

We hypothesize that this performance gap reflects differences in the proof corpora represented in the model's training data. The widespread use of Lean 4 has produced a large corpus of proofs across domains~\cite{mathlib2020,yang2023leandojo}, while the use of Rocq in type-systems research has produced a corpus of mechanized proofs closely aligned with our tasks~\cite{yang2019coqgym,aydemir2008engineering,jang2025mctt}. Isabelle/HOL may therefore be less well represented than Lean 4 in the training data overall and less well represented than Rocq specifically in proofs about type systems.

\FloatBarrier
\subsubsection[Variable-binding encodings]{Variable-binding encodings}
An encoding determines which operations the agent must reason about explicitly. In a \emph{shallow embedding}, a researcher can represent a function in the language under study by a function in the proof assistant. When mechanizing type-system metatheory, researchers use a \emph{deep embedding} in the vast majority of cases. They represent syntax as data so that they can prove theorems by induction on terms. Even then, they must choose how to represent binders~\cite{aydemir2005poplmark}. Substitution under a binder may require renaming a variable to avoid capture or shifting indices to account for the new binding depth. These choices change the auxiliary lemmas an agent needs during proof search.

For each task, we varied the encoding while keeping the proof assistant (Rocq), the target theorem, and the agent (GPT-6.2 Sol with Codex) fixed. Table~\ref{tab:binding-example} shows how the five encodings, including higher-order abstract syntax (HOAS)~\cite{pfenning1988hoas}, represent the same term.

\begin{table}[htbp]
\caption{Five encodings of $\lambda x.\,x\,y$ in the context $[y]$. The variable $x$ is bound and $y$ is free.}
\label{tab:binding-example}
\centering
\small
\renewcommand{\arraystretch}{1.15}
\begin{tabular*}{\linewidth}{@{\extracolsep{\fill}}lll@{}}
\toprule
Encoding & Term & Binding mechanism \\
\midrule
Named & $\lambda x.\,x\,y$ & Explicit variable names \\
Nominal & $[x](x\,y)$ & Atom abstraction and swapping \\
de Bruijn indices & $\lambda.\,0\,1$ & Indices for both $x$ and $y$ \\
Locally nameless & $\lambda.\,0\,y$ & An index for $x$, a name for $y$ \\
HOAS & $\mathsf{lam}\,(\mathsf{fun}\ x \Rightarrow \mathsf{app}\ x\,y)$ & Function abstraction in the metalanguage \\
\bottomrule
\end{tabular*}
\end{table}

\begin{figure}[htbp]
\centering
\includegraphics[width=\linewidth]{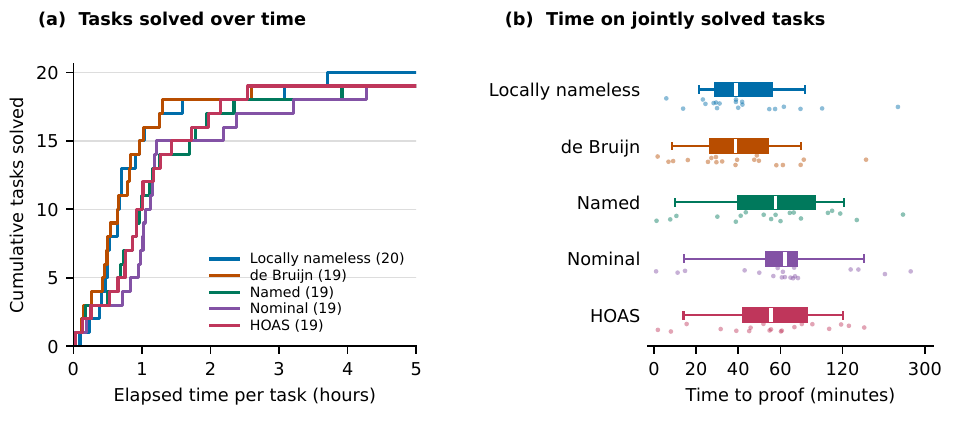}
\caption{GPT-6.2 Sol with Codex on 20 Rocq tasks under five variable-binding encodings. (a) Cumulative number of tasks solved over time. (b) Time to the first accepted proof, including earlier turns, on the 19 tasks solved under all five encodings. Each dot represents one task. Boxes span the 25th to 75th percentiles; white lines mark medians and whiskers mark the 10th and 90th percentiles. The time axis is linear up to 60 minutes and logarithmic thereafter.}
\Description{Sol solved 20 tasks with locally nameless and 19 with each other encoding. Median proof times were 39 minutes for locally nameless and de Bruijn, 58 for named, 63 for nominal, and 56 for HOAS.}
\label{fig:rq3-encodings}
\end{figure}

The choice of encoding mattered most in the first hour (Figure~\ref{fig:rq3-encodings}(a)). GPT-6.2 Sol solved 15 of the 20 tasks with each of the locally nameless and de Bruijn encodings, 10 each with named variables and HOAS, and seven with nominal encoding. After five hours, Sol had solved all 20 tasks with locally nameless and all but Task~049 with each of the other four encodings.

Across the 19 jointly solved tasks (Figure~\ref{fig:rq3-encodings}(b)), median proof times were 39 minutes each for locally nameless and de Bruijn, 56 for HOAS, 58 for named variables, and 63 for nominal encoding. Locally nameless was fastest on eight tasks and de Bruijn on another eight.

Locally nameless and de Bruijn are two widely used representations of variable binding in programming languages research~\cite{debruijn1972,aydemir2008engineering}. We hypothesize that the model's training data contain more Rocq type-system proofs using these encodings than proofs using named or nominal encodings, making the model more familiar with the corresponding substitution lemmas and proof patterns. The representations themselves may also contribute to the difference: locally nameless and de Bruijn represent terms that differ only in the names of bound variables as the same syntactic term, whereas proofs using named or nominal encodings may require explicit reasoning about freshness or renaming~\cite{gabbay2002nominal,aydemir2008engineering}.
For researchers who can choose how to represent binders in Rocq, our results favor locally nameless or de Bruijn indices when time to proof matters. With five hours per task, however, the choice among the five encodings made little difference to the final success rate.

\FloatBarrier
\subsection[RQ3: Comparing Agent-Generated Proofs with the Original Authors' Proofs]{RQ3: Comparing Agent-Generated Proofs with the Original Authors' Proofs}
How do agents organize proofs compared with the researchers who developed the type systems? As a first step, we measure proof length and the number of named functions. Although fewer lines of code do not necessarily imply higher proof quality, we believe they can indirectly reflect better proof organization. Assessing readability and maintainability would require further review.

For each Rocq task an agent solved, we compare its proof with the original authors' proof of the same theorem. We count lines of code and named functions. Both counts cover the target proof and the auxiliary definitions and lemmas it uses, but exclude code supplied with the task. For function counts, we exclude tasks in which the original authors defined no functions.

\begin{figure}[!htbp]
\centering
\includegraphics[width=\linewidth]{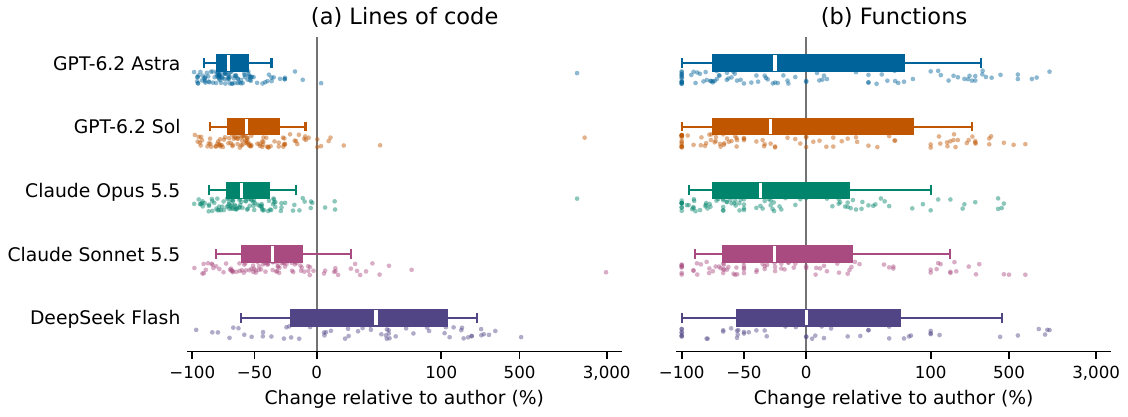}
\caption{Proof size relative to the original authors' proofs: (a) percentage change in lines of code and (b) percentage change in the number of functions defined. Each dot represents one task solved by the agent. Negative values mean the agent used fewer lines or defined fewer functions. Boxes span the middle 50\% of values; white lines mark medians and whiskers mark the 10th and 90th percentiles. The percentage scale is linear within $\pm100\%$ and logarithmic beyond.}
\Description{Four models typically use fewer lines than the original authors; DeepSeek Flash typically uses more. Function counts vary in both directions for all five models.}
\label{fig:rq4-proof-size}
\end{figure}

Astra, Sol, Opus, and Sonnet each used fewer lines of code than the original authors on more than 80\% of the tasks they solved (Figure~\ref{fig:rq4-proof-size}(a)). The median reductions were 71\%, 56\%, 61\%, and 35\%, respectively. DeepSeek Flash showed the opposite pattern, with a median increase of 48\%. The same four models also defined fewer functions, though the reductions were smaller: the median reduction ranged from 25\% to 37\% across models (Figure~\ref{fig:rq4-proof-size}(b)). For DeepSeek Flash, the median change in function count was zero.

Overall, Astra, Sol, Opus, and Sonnet tended to write more concise proofs than the original authors, whereas DeepSeek Flash tended to write longer ones. This pattern is consistent with their performance on PL-Bench: the first four models solved 90\% to 99\% of the tasks, compared with 56\% for DeepSeek Flash.

%% file: discussion.tex
\section{Discussion}
\label{sec:discussion}

\subsection[Implications for Mechanized Proofs in Computer Science]{Implications for Mechanized Proofs in Computer Science}
Our results suggest that, for most PL papers with formalized definitions and theorem statements, providing mechanized proofs is now a realistic expectation. Researchers can delegate much of the proof construction to LLM agents while retaining responsibility for ensuring that the formal definitions, theorem statements, and assumptions capture their intended claims. More broadly, we advocate making mechanized proofs a standard practice across computer science. For example, we encourage authors presenting algorithms in pseudocode to use proof assistants such as Rocq to establish their correctness and verify claimed complexity bounds under explicit cost models.

In AI-assisted mathematics, researchers rely on proof assistants to check proofs generated by LLMs. Our results show that LLM agents can, in turn, help researchers prove the correctness of the algorithms that proof assistants use. On the three tasks drawn from McTT~\cite{jang2025mctt}, four of the five agents proved both completeness and soundness of normalization by evaluation (Tasks~27 and~28). Three of those four also proved soundness and completeness of the bidirectional type-checking algorithm (Task~94).

These results suggest that researchers could use formal verification earlier in the design of a proof assistant. For example, to speed up proof checking, a kernel designer might consider several \emph{conversion algorithms} for deciding definitional equality. Even if the underlying type theory remains unchanged, the designer must still prove that each algorithm accepts exactly the pairs of terms that the theory deems definitionally equal. Delegating these proofs to LLM agents could reduce the cost of verifying each candidate, allowing researchers to assess correctness alongside performance as they explore alternative designs.

\subsection{Threats to Validity}

\textbf{Training data contamination.} Models may have seen the original Rocq proofs during training. To assess this risk, we first compared six tasks drawn from two papers published after all five models' reported knowledge cutoffs with the remaining 94 tasks. Four agents solved all six recent tasks, and DeepSeek Flash solved five. None of the five agents had a lower success rate on these six tasks than on the remaining 94. For our experiments, we also created the Lean~4 and Isabelle/HOL translations and the alternative variable-binding encodings. Although the model had not seen these versions during training, its success rate did not drop sharply relative to the corresponding original Rocq tasks. Taken together, these comparisons suggest that training data contamination had little effect on our results.

\textbf{Run-to-run variability.} Under identical settings, an agent may solve a task in one run but not another, or take different amounts of time to find a proof. We allow five hours per task so that an agent has time to recover from an unsuccessful proof attempt rather than fail because of a short timeout. Aggregating proof times across 100 or 20 tasks makes the overall results less sensitive to fluctuations in proof time on any single task.

\textbf{Prompt sensitivity.} Even semantically equivalent prompts may lead agents to adopt different proof strategies and thus produce different results~\cite{sclar2024prompt}. Given the number and diversity of tasks in PL-Bench, we conjecture that these effects are weakly correlated across tasks and close to zero on average. We therefore expect them to largely cancel out in the aggregate results.

\subsection{Future Work}

PL-Bench evaluates agents on theorems that human experts have formulated about type systems they have designed. In Task~007, for example, the authors designed a cast language and showed that casts characterize equality between equi-recursive types~\cite{zhou2024casts}. The agent must prove both directions of this correspondence, but the theorem statement already supplies the key insight: using casts to characterize type equality.

In future versions of PL-Bench, we plan to study whether agents can conduct type-system research independently, from proposing typing rules to identifying and proving their key properties. One direction is to ask agents to diagnose and repair a faulty design. Given a type system that fails to preserve types under reduction, can an agent construct a counterexample, identify the rule responsible, and repair it? Several repairs may restore type preservation but accept different sets of programs. We would therefore evaluate each repair both on whether it restores preservation and on whether it retains the programs the language is intended to support.
A second direction is to ask agents to simplify an existing formalization without changing the language or the theorem. RustBelt~\cite{jung2018rustbelt}, for example, uses the Iris framework~\cite{jung2018iris} to prove a soundness result for its core language. Could an agent establish the same result using fewer logical principles? The goal is a simpler explanation of why the type system is sound, not merely a shorter proof script.

%% file: conclusion.tex
\section{Conclusion}
\label{sec:conclusion}

We introduced PL-Bench, a benchmark for evaluating LLM agents on theorem proving in type-system research. It comprises 100 type-system metatheory proof tasks drawn from programming languages papers published over the past decade. With a five-hour budget per task, four of the five agents solved at least 90 tasks, and the strongest, GPT-6.2 Astra, solved 99. These results show that once researchers have defined a type system and stated the theorems they wish to prove, they can delegate most of the formal proof work to leading LLM agents. We hope PL-Bench encourages the use of these agents in type-system research, particularly in the development and verification of proof assistants.